# High-Voltage Endurance Tests for PCB-Based Capacitor Burn-Through Monitors

**Willem Langeveld[a], Alyssa Prinz[a], Rebecca Armenta[a], John Dusatko[a] and Eliazar Ortiz[a]**

[a] *SLAC National Accelerator Laboratory,*
*Linac Coherent Light Source,*
*2575 Sand Hill Road,*
*Menlo Park, CA 94025*
*USA*
*E-mail*: wgl@slac.stanford.edu

ABSTRACT: Safe containment of X-ray and particle beams that have sufficient power density to bore holes through their enclosures can be a challenge. The X-Ray Flux Capacitor burn-through monitor is designed to rapidly detect such events, facilitating automatic shutoff of the beam before it can escape. The device is a parallel plate capacitor implemented as a 10-layer printed circuit board operating continuously at a nominal 1000 V operating voltage. We report accelerated life tests of 32 units made by four different manufacturers to determine the expected lifespan of the device under normal operating conditions. Two populations were observed. A small population consisting of 3 early failures (i.e., spontaneous shorts) was analyzed using a standard Weibull analysis and shown to be an early-mortality population of units with localized dielectric weak spots (such as voids or inclusions permissible under standard non-HV commercial PCB specifications). All three failures occurred before 1 year of equivalent time of operation. Burn-in screening of around 8 equivalent years would eliminate such weak units and is recommended. The remaining population of 29 units had 1 late failure, and 28 units survived all tests. A 1-parameter Weibull (Weibayes) analysis was used for each test with conservative assumptions. Life expectancies ($B_{0.1}$ and $B_1$ life) of 30.5 years for 0.1% and 54 years for 1% of units to fail were determined, provided that early-mortality units are screened out by a burn-in test.

# Contents

# 1. Introduction

The X-Ray Flux Capacitor burn-through monitor (BTM) is a parallel-plate capacitor, designed to short upon burn-through by the X-ray beam, implemented as a 10-layer printed circuit board (PCB) operating continuously at a nominal 1000 V potential. Such units were tested in X-ray beam at the XCS and XPP facilities at LCLS [1][2][3], demonstrating a high reliability of burn-through detection, with no false negatives among 92 units tested. Determining the long-term stability of capacitor BTMs operating under high-voltage stress is, however, a critical component of determining the acceptability of such BTMs in an operational setting.

Reliability issues can arise from two different mechanisms: high-voltage related aging of the dielectric between copper layers of the PCB [4], and localized material or fabrication weak spots (such as micro-voids, inclusions, or local thickness variations that are permissible in standard commercial PCBs), referred to hereafter as early-mortality defects. High-voltage dielectric breakdown is a cumulative, time-dependent wear-out mechanism. The probability of failure (spontaneous short) increases over time, rendering linear extrapolation invalid. Material defect-related failures would appear as an early-mortality population (called “early failures” in the following). Failures occurring after significant accumulated equivalent operating time and outside the early-mortality population are classified here as “late failures”. A key objective of the test program was therefore to explore these mechanisms and, if needed, define an appropriate acceptance-screening procedure for operational deployment. Here, we define a service life requirement of at least 10 years in order to avoid the need for frequent replacement.

To accurately predict the lifespan at nominal operating voltage, accelerated life tests were conducted at elevated voltages, and established non-linear models [5][6] were used to analyze the data.

# 2. Setup

## 2.1 Capacitor BTM Prototype Boards

A total of 29 medium size (195 x 175 $mm^2$ active area) units and 3 small (75 mm outer and 25 mm inner diameter active area) units were used in this test.

**Table 1**. List of tested Boards.

| Experiment | Number of Units in Experiment | Location* | Unit size | Board ID # | Vendor |
| --- | --- | --- | --- | --- | --- |
| 1 | 2 | 1-2 | Medium | 101-102 | A |
| | 6 | 3-8 | Medium | 238-243 | B |
| 2 | 6 | 9-14 | Medium | 244-249 | B |
| | 10 | 15-24 | Medium | 339-348 | C |
| 3 | 3 | 25-27 | Medium | 349-351 | C |
| | 2 | 28-29 | Medium | 409-410 | D |
| | 2 | 30-31 | Small | 259-260 | B |
| | 1 | 32 | Small | 382 | C |

* Location within the array of boards shown in Figure 1.

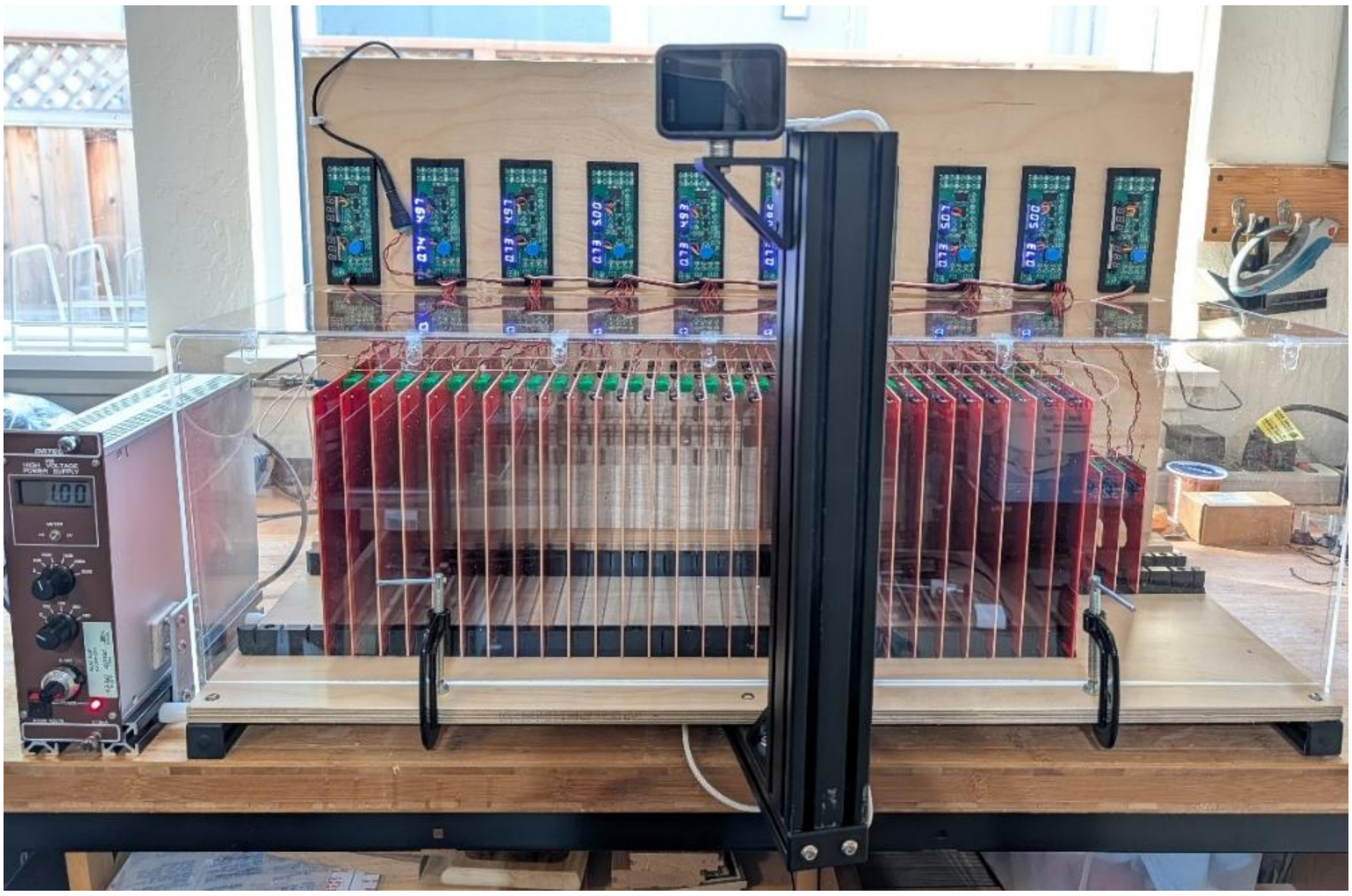

**Figure 1.** The experimental setup.

Table 1 shows a list of the boards used in the three experiments comprising the test and the manufacturers of those boards. Each experiment used a set of boards from different manufacturers: Cirexx [7], JLCPCB [8], PCBWay [9], and Vector Fabrication [10], denoted in the table as A, B, C, and D in random order to preserve vendor anonymity. Details about the boards are provided in references [1], [2] and [3]. The units from each manufacturer came from a single fabrication lot (spare prototypes from the 92-unit beam-test [1]) ordered to standard commercial specifications without high-voltage qualification. The onboard components were all through-hole, three resistors and one connector. They were hand-soldered without reflow. One resistor was removed and replaced for Experiment 3, also by hand. Therefore, the laminates experienced no full-board thermal stress.

The PCBs have 10 layers of 0.5 oz (35 µm thick) copper. The minimum separation between layers is set by the nominal 100 µm thickness of the pressed pre-impregnated FR4 glass-fiber epoxy (prepreg), whereas alternating core layers use thicker (183 µm) rigid FR4. Standard commercial multilayer fabrication typically has a thickness tolerance of roughly $\pm 10\%$, absorbed primarily by the prepreg layers. For the FR4 material, PCBWay lists Shengyi S1141 [10] and JLCPCB includes S1141 among several options [12]. Because S1141 is used by multiple PCB manufacturers, its properties [13] serve as a representative reference, although specific prepreg batches vary by vendor.

While the S1141 datasheet [14] quotes a dielectric breakdown voltage of $> 40$ kV (60 kV typical) measured using IPC-TM-650 2.5.6 [13][15], that metric measures breakdown parallel to the laminations rather than across a thin layer, and perpendicular electric strength (in kV/mm) is not listed. Commercial datasheets for thicker bulk FR4 typically quote a perpendicular electric strength of ~20-25 kV/mm when tested per ASTM D149 [16][17], whereas for thin laminates and prepregs under 0.5 mm, IPC-4101 [18] (via IPC-TM-650 2.5.6.2) specifies a 30 kV/mm minimum, or 2700–3000 V across 90–100 µm.

### 2.2 Enclosure

Figure 1 shows a photograph of an enclosure capable of housing up to 40 capacitor BTM units. All 32 units were installed in the enclosure and connected to high voltage. A coaxial high-voltage connector on the left side of the enclosure provided the high voltage from an Ortec 556 [19] or a Spellman MPS5P10/24/DCC-based [20] high-voltage power supply. The enclosure is safe in that no exposed high voltage is accessible from the outside during operation.

A circuit diagram of the capacitor BTM is shown in Figure 2. High voltage is applied to the capacitor segment of the device through a resistor (4 MΩ in experiments 1 and 2, 10 MΩ in experiment 3). The resistor protects the HV supply and forms an RC circuit together with the capacitance of the device ($C \approx 87–103$ nF for medium-size units [1]), giving an RC time constant of 0.35-0.41 s (0.9-1.0 s with the 10 MΩ resistor in Experiment 3) so that any momentary short produces a sub-second to second-scale voltage drop easily registered by the readout electronics. The voltage on the capacitor is monitored through a separate 1/1000 ratio voltage divider and read out through a monitor output on the BTM.

Readout PCBs were designed to compare the monitor voltage against a settable threshold voltage, usually set at about 75% of the operating voltage. Each readout PCB has 4 inputs and two arrays of 4 LEDs. If a capacitor BTM monitor voltage drops below the threshold voltage, two red LEDs will light up. The first LED lights up whenever the voltage is below threshold, the second latches that condition and will stay lit until a reset button is pushed manually. The readout PCBs were mounted above the enclosure, as shown in Figure 1.

Figure 1 also shows a compact time-lapse digital camera (GoPro [21]) mounted in front of the readout section to record still images at 5- to 30-minute intervals. In practice, a continuously recording laboratory monitoring camera with a view of the readout LEDs provided finer time resolution and pinned down failure timestamps to within approximately 1 minute.

## 3. Measurements

After a burn-in test of 102 hours at the nominal operating voltage of 1000 V, three experiments were performed. An initial sequential step-stress test up to 3000 V using the first 8 boards is discussed in sections 3.1 and 3.2, a longer-duration accelerated life test at 2000 V using the next 16 boards is discussed in section 3.3, and a high-voltage sequential step-stress test from 3100 V to 5000 V using the last 8 boards is discussed in section 3.4. See also Table 1.

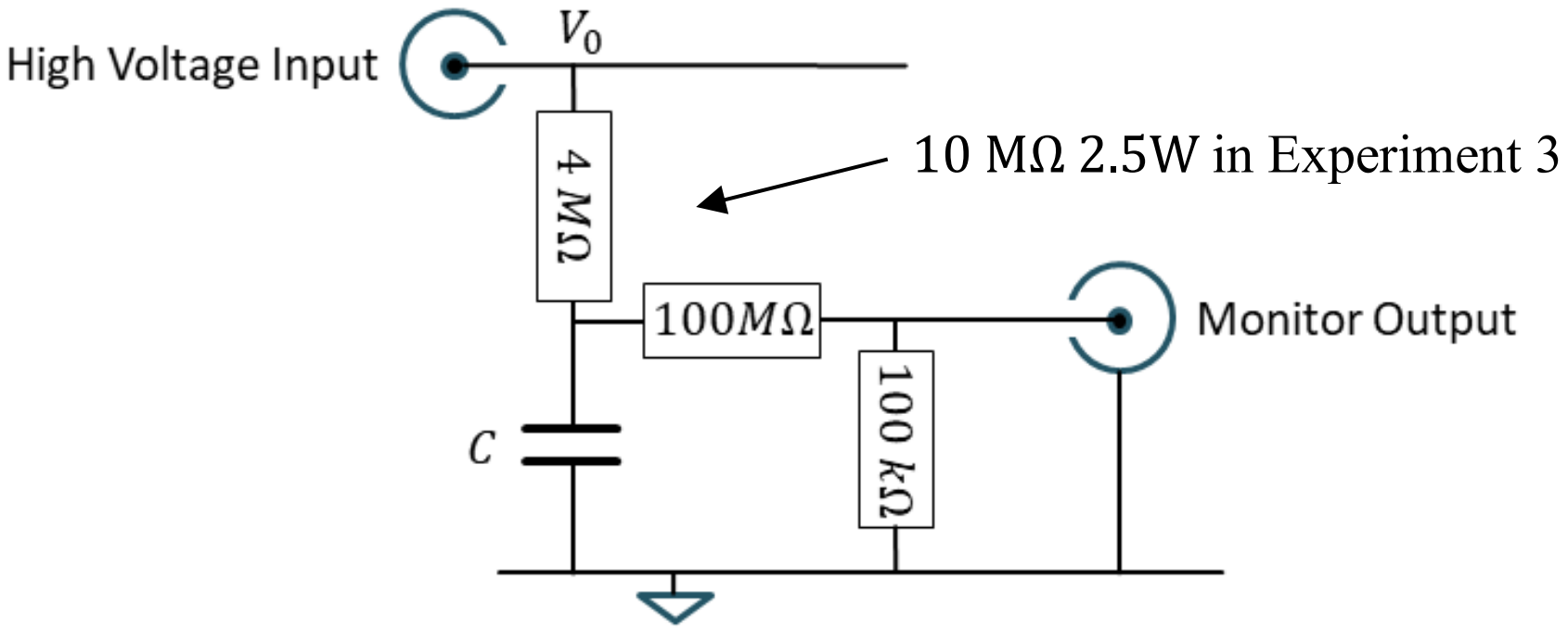

**Figure 2.** Equivalent circuit diagram of the Capacitor BTM. In experiment 3 the 4 MΩ resistor was replaced by a 10 MΩ resistor.

### 3.1 Experiment 1: Initial Sequential Step-Stress Test

A brief exploratory sequential step-stress test of 8 units was performed with voltages up to 3000 V using the Ortec 556 HV power supply. The units were subjected to increasingly high voltages for different durations, as shown in Table 2 and Figure 3. The applied operating voltage is listed in the second column. Because of the configuration of the onboard resistor divider network (4 MΩ and 100 MΩ + 100 kΩ, see Figure 2), the voltage across the FR4 dielectric is a factor of 0.962 lower, resulting in the actual voltage between the capacitor layers listed in column 3 and the dashed line in the Figure, reaching up to 2885 V (within the nominal 2700-3000 V IPC-4101 rating).

### 3.2 Rapid Cycling Tests

The same units were subjected to a series of rapid on/off power cycles (25 second intervals) to evaluate resilience against transient charging currents and simulated voltage loss. The units withstood 5 consecutive cycles at 2500 V, followed by 10 cycles at 3000 V. No dielectric breakdowns or other anomalous events were observed during these transient stress tests. The time constant of the power supply was less than 1 second to come up to full voltage and about 1 to 2 seconds to come down to a low voltage after turning off the high voltage. Given the $RC \approx 0.4$ s charging time constant of each unit, this corresponds to a modest voltage slew rate of roughly 1.5-3 kV/s, with peak charging current $\leq 0.75$ mA.

### 3.3 Experiment 2: Accelerated Life Test

Since no failures (spontaneous shorts) were observed in the first experiment, a longer duration stress test was performed to accumulate significantly more equivalent operating time. A continuous accelerated life stress test of 16 different units was performed at 2000 V for a duration of more than 6 weeks (1104 hours). After about 28 hours, one unit failed, most likely due to a localized dielectric weak spot, such as a void or foreign inclusion in the FR4 prepreg (note that standard non-HV commercial specifications such as IPC-A-600 [22] Class 2 permit minor internal voids). The other 15 units survived the test. Details are shown in Table 3 and Figure 4.

### 3.4 Experiment 3: High Voltage Sequential Step-Stress Test

Since in experiment 2 only a single early failure was observed, the remaining 8 units were subjected to substantially higher electric-field stress in experiment 3 to explore the limits of dielectric endurance and find evidence of wear-out. Table 4 and Figure 5 show the details of this sequential step-stress test, performed using voltages from 3100 V up to 5000 V in 100 V steps. The power supply used here is based on a Spellman MPS5P10/24/DCC module. For this test, the 4-MΩ 1-W high-voltage resistors were replaced (manually desoldered and resoldered) with 10-MΩ 2.5-W ones. Because of this, the applied voltage on the high-voltage rail listed in column 2 of the table leads to an actual voltage across the FR4 dielectric of a factor of 0.909 lower, as listed in column 3. Throughout this test (2821-4550 V actual voltage), the prepreg layers were intentionally stressed near and well above the 2700-3000 V minimum IPC-4101 specification, up to a maximum actual voltage of 4550 V (limited by the available HV power supplies).

Three units failed during this test. Two were deemed early-mortality failures (~2820 V actual) and the third was a late failure (3640 V actual), as discussed below. The remaining five units survived all steps up to 4550 V, indicating that the perpendicular electric strength of defect-free ~100 $\mu$m FR4 layers exceeds 45 kV/mm. Testing above 4550 V would not be useful, since rapid intrinsic breakdown would start to supersede time-dependent dielectric wear-out.

**Table 2.** Experiment 1: Results of initial sequential step-stress test.

| Run | Applied Voltage | Actual Voltage | Time | Number of Boards | Acceleration Factor | Eq. Time at 1000 V | Total Eq. Time at 1000 V | Accumulated Stress |
|---|---|---|---|---|---|---|---|---|
| | (V) | (V) | (Hrs) | | | (Hrs) | (Hrs) | |
| 1* | 1000 | 961.6 | 102.10 | 24 | 1 | 102.1 | 102.1 | 2.61E+09 |
| 2 | 1800 | 1730.8 | 310.08 | 8 | 53 | 16,430.2 | 27,929.2 | 4.87E+18 |
| 3 | 2300 | 2211.6 | 25.05 | 8 | 231 | 5,787.8 | | |
| 4 | 2400 | 2307.8 | 1.28 | 8 | 296 | 380.3 | | |
| 5 | 2450 | 2355.9 | 1.43 | 8 | 334 | 478.8 | | |
| 6 | 2500 | 2403.9 | 1.03 | 8 | 376 | 388.1 | | |
| 7 | 2650 | 2548.2 | 0.95 | 8 | 525 | 499.1 | | |
| 8 | 2700 | 2596.3 | 0.10 | 8 | 585 | 58.5 | | |
| 9 | 2750 | 2644.3 | 2.20 | 8 | 649 | 1,428.7 | | |
| 10 | 2800 | 2692.4 | 0.42 | 8 | 720 | 299.9 | | |
| 11 | 2850 | 2740.5 | 0.30 | 8 | 796 | 238.7 | | |
| 12 | 2900 | 2788.6 | 0.40 | 8 | 878 | 351.3 | | |
| 13 | 2950 | 2836.6 | 0.08 | 8 | 967 | 80.6 | | |
| 14 | 3000 | 2884.7 | 0.33 | 8 | 1,064 | 354.6 | | |
| 15 | 3000 | 2884.7 | 1.08 | 8 | 1,064 | 1,152.4 | | |
| * Of 32 initial units, 8 continued on in this step-stress test. | | | | | | | Total Stress | 4.87E+18 |
| | | | | | | | Min. Characteristic Life | 4.3 years |

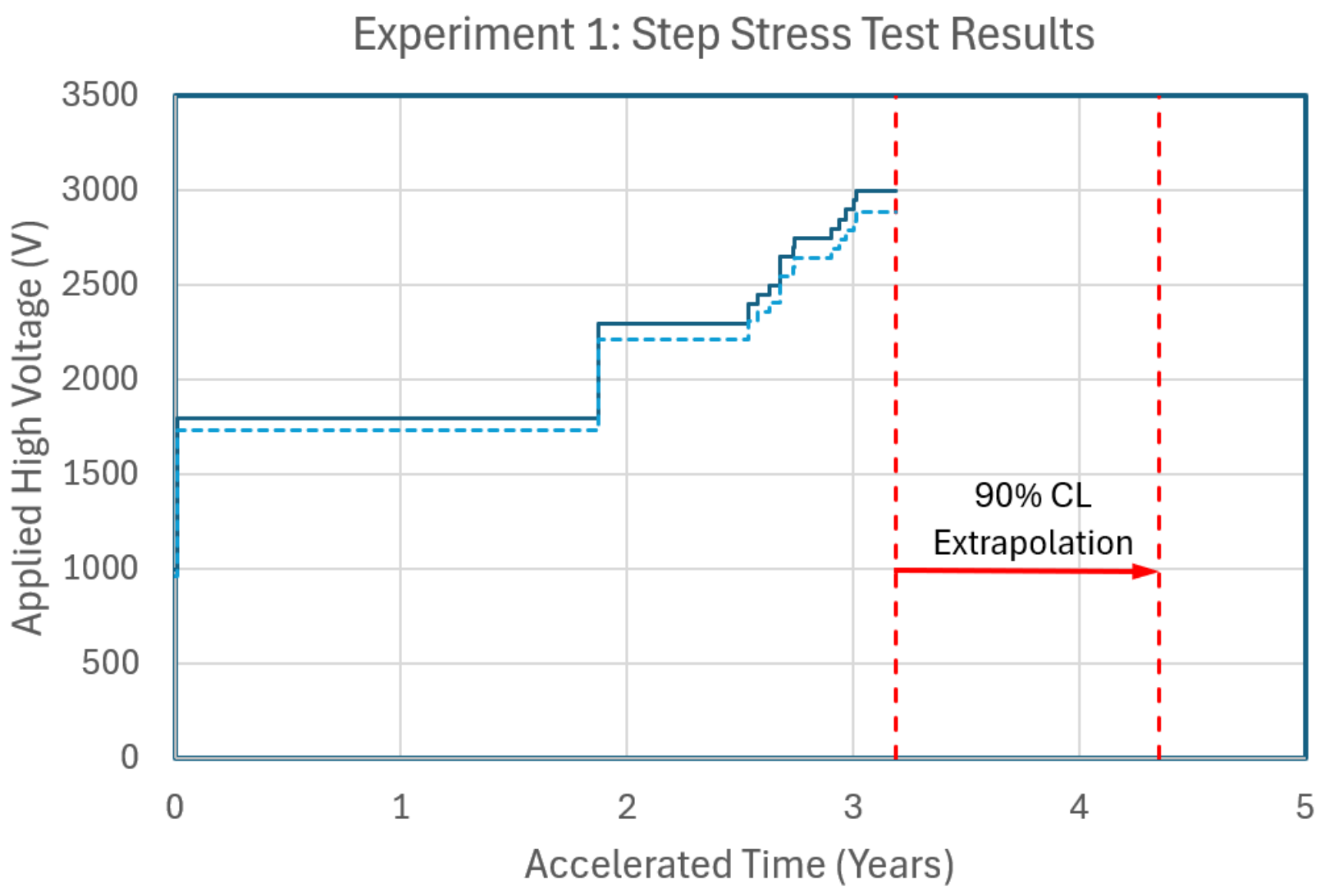

**Figure 3.** Experiment 1: applied voltage vs. accelerated test time, and 90% confidence level (CL) extrapolation.

**Table 3.** Experiment 2: Results of accelerated life test.

| Run | Applied Voltage | Actual Voltage | Time | Number of Boards | Acceleration Factor | Eq. Time at 1000 V | Total Eq. Time at 1000 V | Accumulated Stress |
|---|---|---|---|---|---|---|---|---|
| | (V) | (V) | (Hrs) | | | (V) | (Hrs) | |
| 1* | 1000 | 961.6 | 102 | 16 | 1 | 102 | 102 | 1.74E+09 |
| 16† | 2000 | 1923.2 | 1104 | 15 | 101 | 111,158 | 111,158 | 2.29E+21 |
| * These 16 units underwent an earlier test at 1000V. | | | | | | | Total Stress | 2.29E+21 |
| † Only 15 units used here since one suffered early failure. | | | | | | Min. Characteristic Life | | 20.3 years |

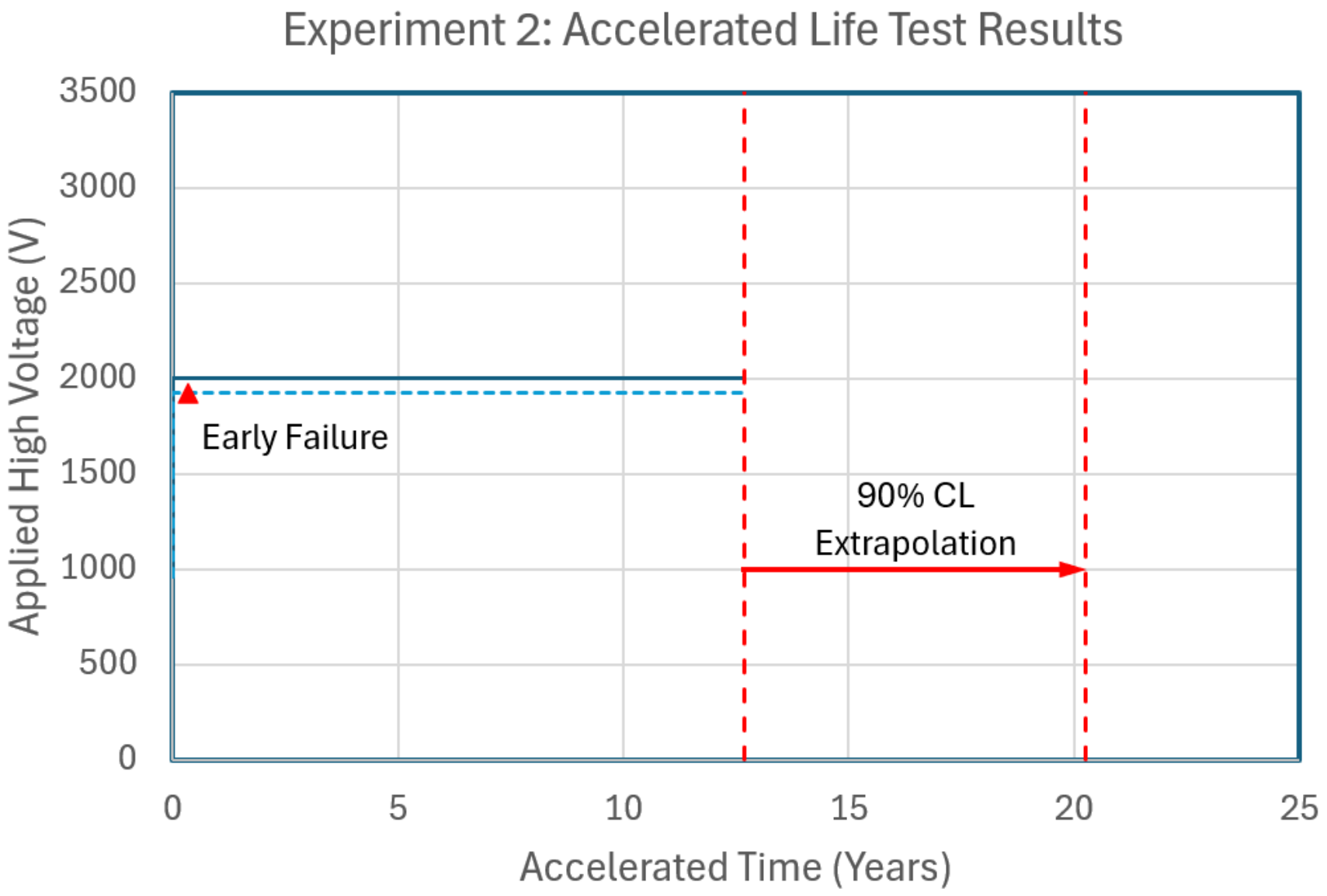

**Figure 4.** Experiment 2: Accelerated life test, and 90% confidence level extrapolation.

# 4. Analysis

## 4.1 Experiment 1: Initial Sequential Step-Stress Test

The survival of all units in the initial sequential step-stress test suggests that the units in this test had no early-mortality defects, such as large voids in the FR4. Since at least two failures are required to perform a standard Weibull analysis, we proceed here with a 1-parameter Weibull analysis, also known as a Weibayes analysis. The details can be found in Appendix A, but we will summarize here.

The Weibull cumulative distribution function of the fraction of failures $F(t)$ at time $t$ is given by:

$$F(t) = 1 - \exp\left(-\left(\frac{t}{\eta}\right)^{\beta}\right) \ , \tag{1}$$

with $\eta$ the characteristic life expectancy of the device to the point where 63.2% fail, and $\beta$ the shape parameter that determines how the failures will cluster. A value of $\beta > 1$ leads to clustering at late times, and $\beta < 1$ indicates that failures occur early on. When $\beta = 1$ the failures are random. Since dielectric wear-out is a time-cumulative process, it is expected that in this case $\beta > 1$, except if there are early failures due to early mortality defects.

**Table 4.** Experiment 3: High voltage sequential step-stress test results.

| Run | Applied Voltage | Actual Voltage | Time | Number of Boards | Acceleration Factor | Eq. Time at 1000 V | Total Eq. Time at 1000 V | Accumulated Stress |
|---|---|---|---|---|---|---|---|---|
| | (V) | (V) | (Hrs) | | | (Hrs) | | |
| 1* | 1000 | 961.6 | 102.1 | 24 | 1 | 102.1 | 102.1 | 2.61E+09 |
| 17† | 3100 | 2821.0 | 75.37 | 6 | 938 | 70,671.7 | | |
| 18 | 3200 | 2912.0 | 50.40 | 6 | 1,122 | 56,535.0 | | |
| 19 | 3300 | 3003.0 | 70.82 | 6 | 1,334 | 94,438.7 | | |
| 20 | 3400 | 3094.0 | 24.58 | 6 | 1,576 | 38,749.9 | | |
| 21 | 3500 | 3185.0 | 24.00 | 6 | 1,853 | 44,474.0 | 602,673.3 | |
| 22 | 3600 | 3276.0 | 24.42 | 6 | 2,167 | 52,923.0 | | |
| 23 | 3700 | 3367.0 | 24.00 | 6 | 2,523 | 60,556.8 | | |
| 24 | 3800 | 3458.0 | 24.83 | 6 | 2,924 | 72,616.3 | | |
| 25 | 3900 | 3549.0 | 24.00 | 6 | 3,375 | 80,988.4 | | |
| 26†† | 4000 | 3640.0 | 48.05 | 5 | 3,879 | 186,373.6 | | 1.95E+25 |
| 27 | 4100 | 3731.0 | 24.07 | 5 | 4,442 | 106,892.6 | | |
| 28 | 4200 | 3822.0 | 23.88 | 5 | 5,068 | 121,036.0 | | |
| 29 | 4300 | 3913.0 | 24.00 | 5 | 5,763 | 138,307.7 | | |
| 30 | 4400 | 4004.0 | 24.00 | 5 | 6,532 | 156,770.1 | | |
| 31 | 4500 | 4095.0 | 2.02 | 5 | 7,381 | 14,885.8 | 799,346.0 | |
| 32 | 4600 | 4186.0 | 1.98 | 5 | 8,317 | 16,495.0 | | |
| 33 | 4700 | 4277.0 | 2.02 | 5 | 9,345 | 18,845.3 | | |
| 34 | 4800 | 4368.0 | 2.00 | 5 | 10,472 | 20,943.9 | | |
| 35 | 4900 | 4459.0 | 2.00 | 5 | 11,705 | 23,410.8 | | |
| 36 | 5000 | 4550.0 | 2.00 | 5 | 13,052 | 26,104.7 | | |
| * Of 32 initial units, 8 continued on in this step-stress test. | | | | | | | Total Stress | 1.95E+25 |
| † Only 6 units used (2 early failures at 3100 V) | | | | | | | Min. Characteristic Life | 194.5 years |
| †† One unit failed in this run | | | | | | | Incl. Failure | 170.6 years |

For dielectrics, the value of $\beta$ is expected to range from 0.5 to 3 ([4], section 14.1.2). With zero failures, determining $\beta$ from the data is not possible, and we will therefore use an overly conservative assumption of $\beta = 4$. This is conservative because it assumes that wear-out failures cluster at late times and thus the absence of detected wear-out-related failures will reduce the allowed confidence-level extrapolation for the life expectancy.

As shown in Appendix A, with zero failures the Weibayes estimate for the lower bound on the characteristic life expectancy $\eta_{0,\text{lower}}$ at confidence level $C$ is given by equation (20):

$$\eta_{0,\text{lower}} = \left[ \frac{\sum_i N_i \, t_{\text{eq},i}^{\beta}}{-\ln(1 - C)} \right]^{\frac{1}{\beta}} \quad ,$$

where $N_i$ is the number of units used in test $i$ and the equivalent testing time $t_{\text{eq},i}$ at the nominal voltage is given by:

$$t_{\text{eq},i} = t_i \, A_{f,i} \quad .$$

Here, the acceleration factor $A_{f,i}$ follows from the threshold inverse power law:

$$A_{f,i} = \left( \frac{V_i - V_t}{V_0 - V_t} \right)^n \quad ,$$

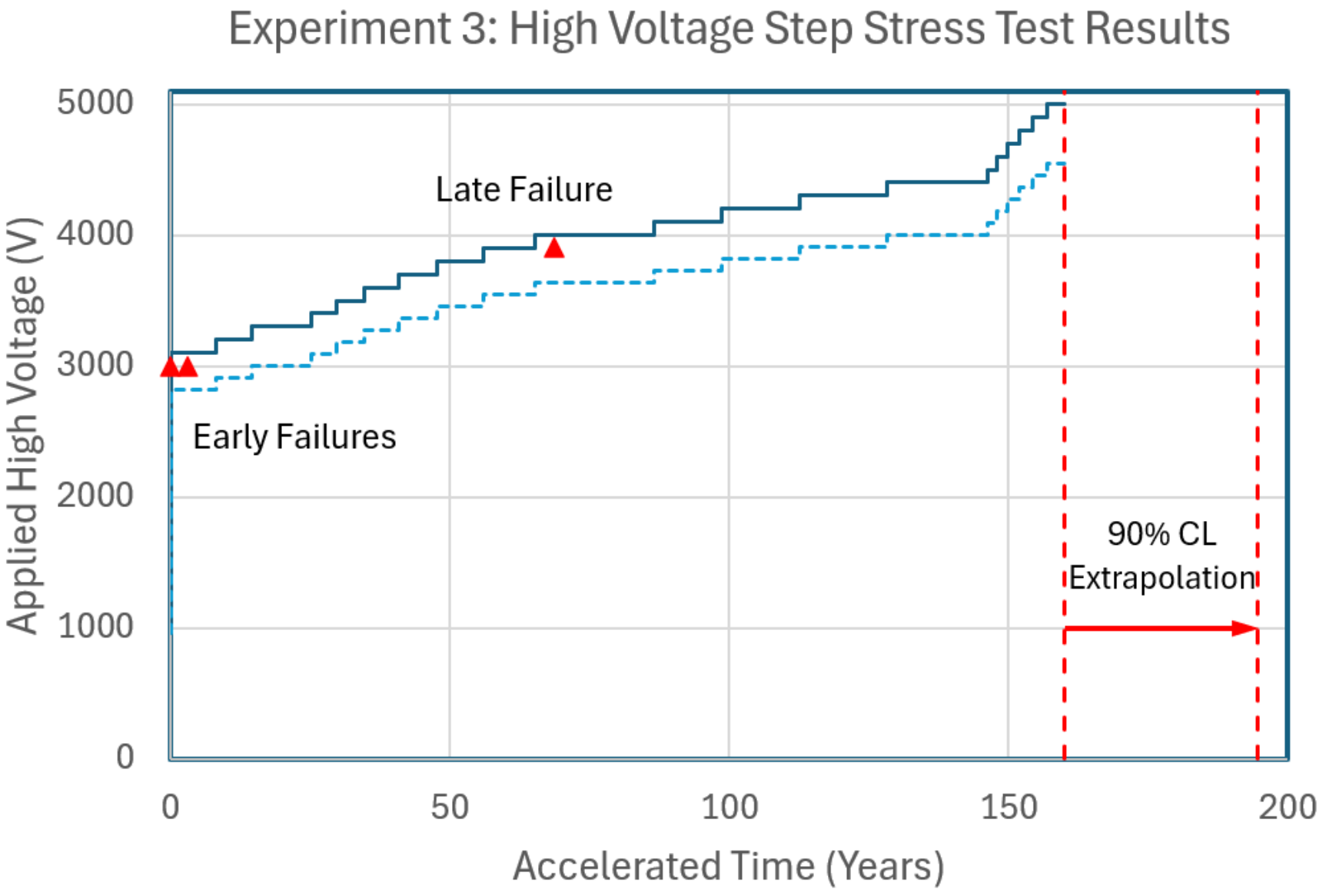

**Figure 5**. Experiment 3: High voltage step-stress test: applied voltage vs. accelerated test time, and 90% confidence level extrapolation.

**Table 5.** Summary of conservative model assumptions.

| Parameter | Symbol | Value |
| --- | --- | --- |
| Weibull Shape Parameter | $\beta$ | 4 |
| Voltage Endurance Coefficient | $n$ | 5 |
| Partial Discharge Inception Voltage | PDIV, $V_t$ | 327 V |

where $V_i$ is the actual voltage applied to the units, $V_0$ the nominal actual operating voltage, and $V_t$ the Partial Discharge Inception Voltage (PDIV) threshold below which no partial discharge damage can occur. The exponent $n$ is the Voltage Endurance Coefficient, which for polymers is generally between 5 and 20 ([4], section 14.2.1) but is likely to be larger than 7, see Appendix B. Here we assume a conservatively low value of $n = 5$. In Appendix C we establish that a worst-case value for $V_t = 327$ V. The model assumptions are summarized in Table 5.

When test voltages exceed nominal dielectric strength specifications (as in Experiment 3), high-field degradation mechanisms may increase the failure rate more than in the normal operating regime. When using the inverse power law model, any premature failure or shortened survival time caused by such over-stressing yields an underestimated (i.e., even more conservative) lower bound $\eta_{0,\text{lower}}$ for nominal operation when extrapolated back to 1000 V using the already conservatively small exponent $n = 5$.

With these conservative assumptions, the acceleration factor is computed, as listed in Table 2 column 6. The corresponding equivalent time is shown in column 7. In a test where the same units are used for each step in voltage, the equivalent times need to be added to provide a total equivalent time, see column 8. With that, the entries summed over in the numerator of the Weibayes formula are calculated and displayed as the cumulative stress in column 9. The two entries in that column (one for the initial 102 hours of burn-in at 1000V and the other for this test) are added and the expected lower bound on the characteristic life expectancy $\eta_{0,\text{lower}}$ is obtained from the formula. After converting to years, we arrive at a lower bound on the characteristic life expectancy of the capacitor BTMs, when operated at a continuous 1000 V applied voltage, of at least 4 years based solely on this short-duration exploratory experiment. In experiments 2 and 3 we aim to improve on this estimate.

## 4.2 Experiment 2: Long Duration Stress Test

A total of 16 separate units not used in Experiment 1 (having undergone only the initial 102 hours of operation at 1000 V) were subjected to more than 6 weeks (1104 hours) of operation at 2000 V. After 28.7 hours, one unit failed; the remaining 15 units survived the entire test. The early failure is shown in Figure 4 as a red triangle and is assumed to be due to a localized dielectric weak spot. We discuss the failure and burn-in screening for early-mortality units in more detail in section 4.4.

Table 3 and Figure 4 show the results of the analysis of the remaining 15 units. Since all units were subjected to 102 hours of initial burn-in at 1000 V, this is also listed in the table and included in the calculation. Using the conservative assumptions listed in Table 5, we arrive at an improved lower bound for the characteristic life expectancy of the capacitor BTMs of more than 20 years when operated at 1000 V. This now assumes that early mortality units have been screened out using a burn-in procedure.

## 4.3 Experiment 3: High-Voltage Sequential Step-Stress Test

Since no late-time failures were observed in experiment 2, a high-voltage sequential step-stress test was performed with the remaining 8 units at voltages of 3100 V to 5000 V in steps of 100 V in an effort to further improve the life expectancy estimate and look for signs of high-voltage-related wear-out. The units were kept at each step for at least ~24 hours, and in some cases longer, see Table 4 and Figure 5.

Immediately after the test started at 3100 V (2821 V actual, already near the nominal 30 kV/mm IPC-4101 minimum specification), one unit failed, and about 7 hours later, another unit failed. The remaining 6 units were subjected to increasingly high voltage, until another unit failed at 4000 V (3640 V actual), after a total of 350 hours of calendar time. While 2821 V approaches the commercial specification limit, all 8 units in Experiment 1 and 6 of 8 units in this experiment survived this regime, indicating that the first two failures occurred at localized dielectric weak spots rather than due to over-stress (see section 4.4).

The late failure at 3640 V (~36-40 kV/mm) occurred well above the 30 kV/mm IPC-4101 minimum specification and approaches the empirical electric strength of more than 45 kV/mm demonstrated by the surviving units. Even in this over-stressed regime, where the voltage endurance coefficient is likely to be even larger and thus our estimates are even more conservative, the failure occurred at an equivalent time of about 69 years at 1000 V. The failures are indicated with red triangles in the Figure.

Two analytical approaches were considered. We can either ascribe the late failure to inadequate FR4 (see section 4.4) and essentially ignore it, or take it seriously and count it as an actual failure. If we ignore the failed unit for the rest of the test, we arrive at a characteristic life expectancy of over 190 years when operated at 1000 V. Treating the failure as a wear-out event and combining it with the five units that survived the test, we can use equation (21) in Appendix A to compute a lower limit for a test with one failure (i.e. $r = 1$ in the formula):

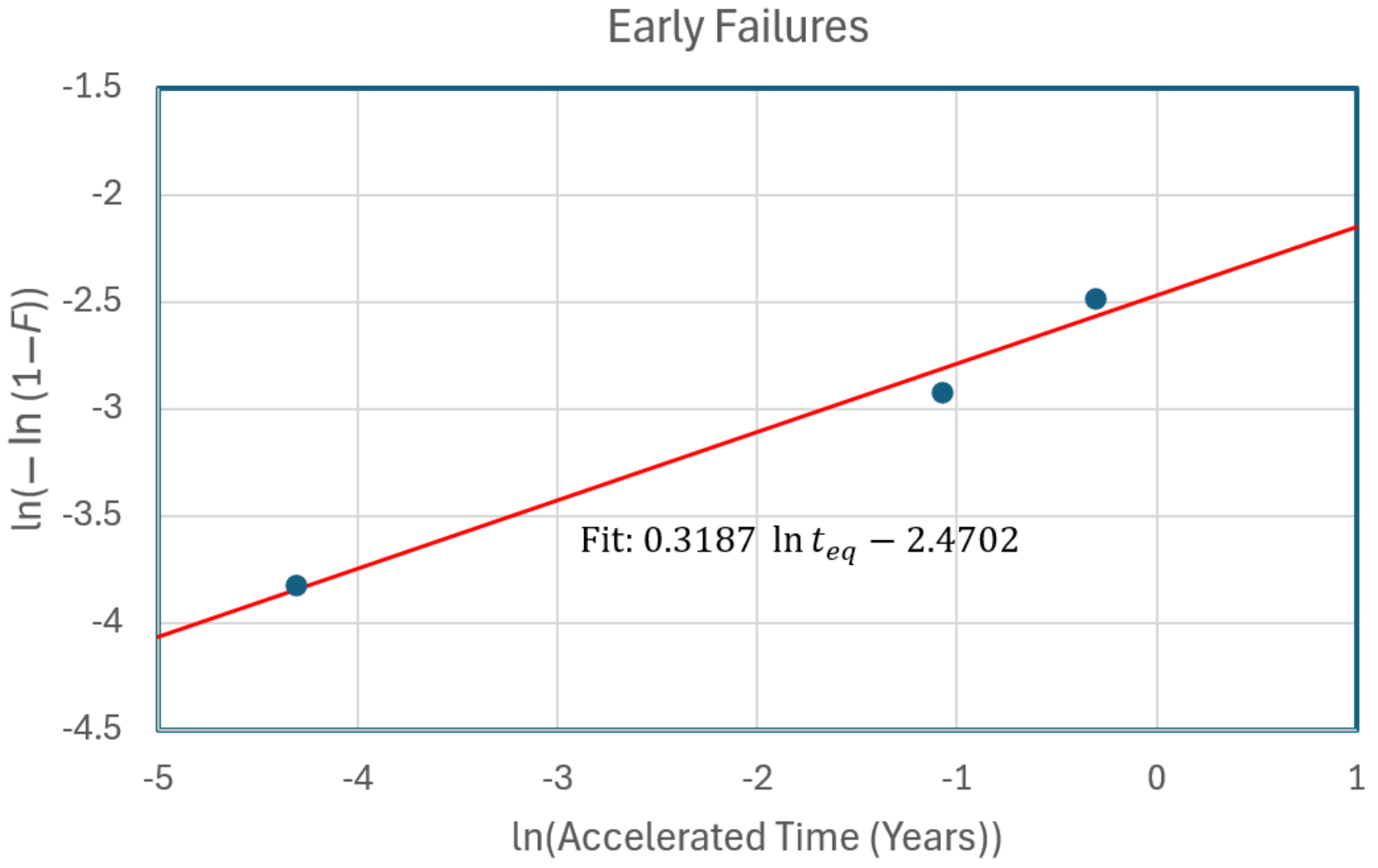

**Figure 6.** Weibull plot of early failures.

$$\eta_{0,\text{lower}} = \left[\frac{2\sum_i N_i\, t_{\text{eq},i}^{\beta}}{\chi^2_{C,2r+2}}\right]^{\frac{1}{\beta}} = \left[\frac{2\sum_i N_i\, t_{\text{eq},i}^{\beta}}{\chi^2_{C,4}}\right]^{\frac{1}{\beta}} = \left[\frac{2\sum_i N_i\, t_{\text{eq},i}^{\beta}}{7.779}\right]^{\frac{1}{\beta}} \quad .$$

Using the computed equivalent lifetimes for all 6 units (69 years for the failed unit and 160 years for the 5 remaining units), we arrive at a 90% confidence level estimated characteristic life expectancy of 171 years. We conclude that the late failure does not materially affect the operational reliability estimate.

## 4.4 The Failed Units

All failures in these tests have been of units made by the same manufacturer. It should perhaps be mentioned that none of the manufacturers were informed beforehand that the units were going to be tested at high voltages.

With 3 early failures and one late failure and the remaining 28 units surviving all tests, a bimodal wear-out distribution is indicated: the primary population is subjected to long-term dielectric wear-out with $\beta > 1$. The three early failures constitute a small early mortality subpopulation with $\beta < 1$, probably caused by material defects. It is therefore necessary to use a burn-in testing procedure that would guarantee elimination of early-mortality units before deployment.

For the early failures we use a standard Weibull analysis, see Appendix A, equation (7). Figure 6 shows the Weibull plot for the early failures, one that occurred at 2000 V and two at 3100 V. The points in the graph represent the three failures. A linear fit was performed on the data, as shown by the red line in the graph. The slope of the line yields $\beta = 0.3187$, which is consistent with the early failure hypothesis. Although the 32 units were divided among three experiments with different voltage sequences, the 28 surviving units and the one late failure were tested well beyond the early-failure time window of less than 0.8 equivalent years, justifying the use of all 32 units as the total sample size.

Because the linear fit is derived from only three failures, the statistical uncertainties on the fitted parameters are inherently large. However, the conclusion that these three events represent an early-mortality subpopulation rather than wear-out does not rely solely on the precision of the fit. First, if all units belonged to a single population with $\beta \geq 1$, observing three failures below 0.8 equivalent years while 28 units survived up to 3.2-160 equivalent years would be statistically incompatible with a wear-out distribution. Second, because the remaining population is analyzed separately using a 1-parameter Weibayes analysis, the wide confidence interval on the early-failure slope $\beta$ does not affect the characteristic life estimate ($\eta_{0,\text{lower}}$) of the main population, where small-sample uncertainty is accounted for directly through the one-sided 90% confidence level chi-square denominator ($\chi^2_{0.9,2r+2}$).

The demonstrated existence of early failures strongly suggests the need for burn-in screening to eliminate early-mortality units before deployment. To determine a duration for the burn-in screening we use the following model. Neglecting vendor-lot correlations for the moment (discussed below), the best estimate from the data for the fraction of units with early failures is 3/32 = 9.3%. Assuming that the number of early failures in a 32-unit sample follows a Poisson distribution across possible future deliveries, a one-standard-deviation upward fluctuation to $3 + \sqrt{3} \approx 4.7$ early failures was assumed for the model, yielding a maximum early failure fraction of $(3 + \sqrt{3})/32 = 14.8\%$.

We now normalize the Weibull cumulative failure distribution $F(t_{\text{eq}})$ derived from the fit with this empirically derived maximum fraction of early-mortality units:

$$\text{Early Failure Fraction}(t_{\text{eq}}) = \min\left(1, \frac{F(t_{\text{eq}})}{0.148}\right), \tag{2}$$

ensuring that the early failure fraction cannot exceed 0.148. The fraction of early-mortality units that remain at time $t_{\text{eq}}$ is therefore:

$$\text{Remaining Early Failure Fraction}(t_{\text{eq}}) = 1 - \min\left(1, \frac{F(t_{\text{eq}})}{0.148}\right). \tag{3}$$

Figure 7 shows a graph of the fraction of remaining early-mortality units vs. equivalent time. The three failures are shown as the red triangles. All measured failures happened at less than 1 year of equivalent time. The curve shows that by year 8 no early-mortality units remain.

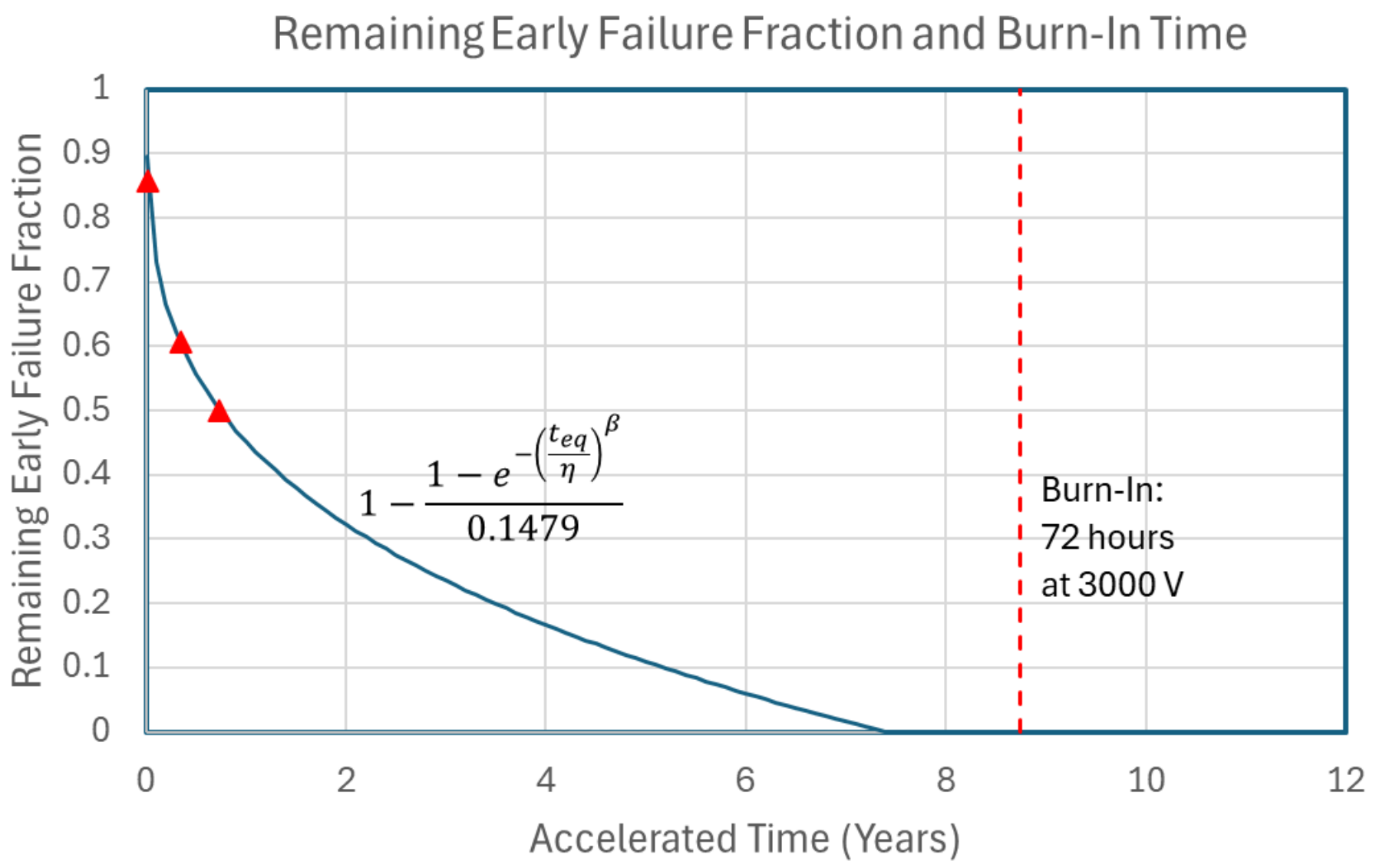

**Figure 7.** Remaining early failure fraction vs. equivalent time, and proposed burn-in schedule.

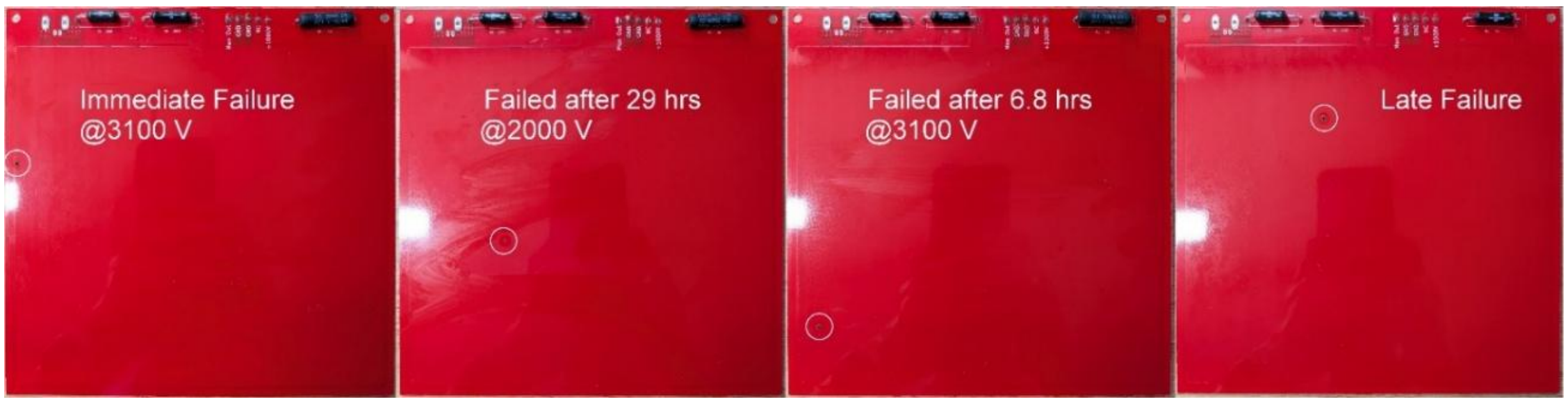

**Figure 8.** Images of the rear side of the failed units in order of equivalent failure time. Circles indicate the location of the short.

This model suggests a burn-in acceptance test that eliminates early-mortality units by testing them for an equivalent time of more than 8 years. This can be accomplished using a 72-hour test at 3000 V (about 8.7 equivalent years, as indicated by the vertical dashed line in Figure 7), which provides a more than tenfold safety margin over the latest observed early failure (about 0.8 equivalent years) despite the uncertainties in the three-point fit.

In addition to the conservative assumptions listed in Table 5, the defect fraction was also conservatively assumed to be larger than the 3 units found.

We further note that all failed units were made by the same manufacturer. All four units failed in the same way, with a clear burn mark on the rear side of the unit, see Figure 8. The classification of these failures is based on their electrical breakdown signatures (permanent resistive shorts) and visual inspection of the burn marks. Further investigation was not indicated, since any evidence of the failure mechanism is likely destroyed by the arc-flash sequence. Because the boards underwent no reflow oven heating and all four failures occurred in the active area consisting of copper planes only, well away from the board edges and the hand-soldered through-hole components, both soldering thermal stress and surface flashover were ruled out in favor of internal dielectric failure at localized weak spots such as prepreg micro-voids, particulate inclusions, or local thickness variations that are still within non-HV commercial tolerances.

All four failures occurred in 4 out of 14 boards from a single supplier, whereas zero failures occurred in the 18 units from the other three manufacturers. Because for a given vendor the boards came from a single production lot, the units in that lot share the same FR4 prepreg batch and production process, so the results for that vendor are correlated. Note that accounting for such correlation strengthens reliability in an operational setting: when in the quality assurance test multiple burn-in failures are observed, rejecting the entire lot is preferred to removing only the failed units. Also, for production orders, adding a high-voltage operation requirement to the specification allows the vendor to select higher-grade, low-void FR4 laminates and tighter manufacturing controls. In combination, HV specification, rejection of anomalous batches, and mandatory 72-hour burn-in screening at 3000 V provide a conservative, vendor-agnostic safeguard for operational deployment.

## 5. Results and Conclusion

Accelerated life testing was performed on capacitor BTMs to evaluate their long-term high voltage endurance under a nominal operating voltage of 1000 V. The test campaign consisted of an initial sequential step-stress test up to 3000 V, a 6-week continuous stress test at 2000 V, and a high-voltage sequential step-stress test at 3100 V to 5000 V.

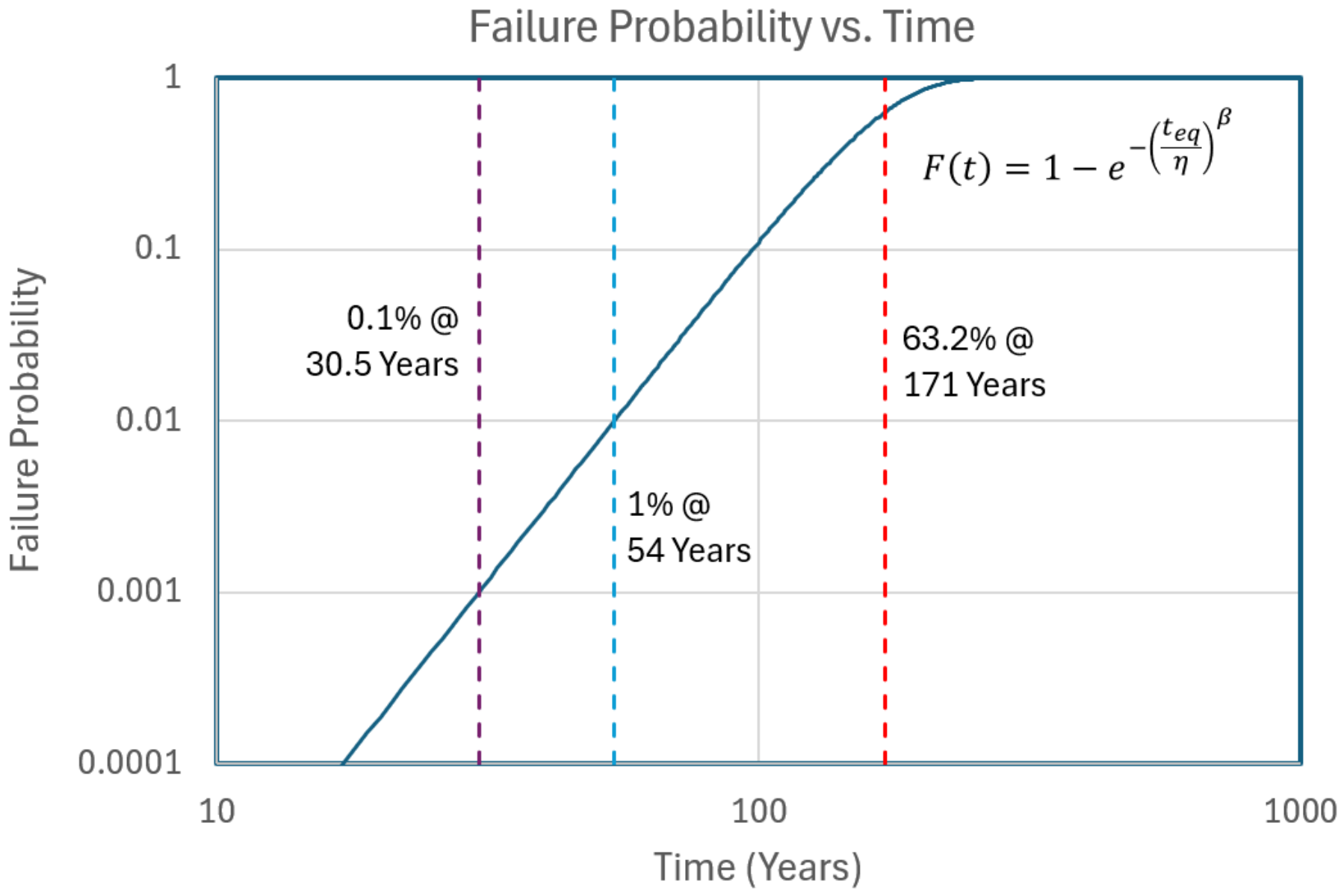

**Figure 9.** Failure probability vs. time for $\eta = 171$ years and $\beta = 4$.

The initial sequential step-stress test yielded no failures. To extract a life expectancy from this data, a conservative Weibayes analysis was used with the conservative wear-out parameters listed in Table 5. This brief test already establishes a minimum characteristic life expectancy of more than 4 years at nominal 1000 V operation at 90% confidence level.

To improve on this initial estimate, a 6-week continuous stress test at 2000 V was conducted, and one early failure occurred. Analysis of the 15 surviving units under the same conservative assumptions yields a characteristic life expectancy of more than 20 years at 90% confidence level at continuous 1000 V operation.

Again, no late-time spontaneous shorts were observed during this test. Therefore, a high-voltage sequential step-stress test was performed at voltages between 3100 V and 5000 V. This test recorded 2 early failures and 1 late failure. Treating the failure as a wear-out event yields an equivalent characteristic life of more than 171 years at 90% confidence level.

Figure 9 shows a plot of the Weibull distribution, showing the cumulative failure probability vs. time for $\eta = 171$ years (red dashed line) and $\beta = 4$. Also shown are dashed purple and blue vertical lines at the times by which 0.1% and 1% of units are likely to have failed. These B0.1 and B1 life expectancies are 30.5 and 54 years respectively. This suggests that the units might need to be replaced every 30-50 years.

Analysis also demonstrated that the three early failures are due to early mortality, likely caused by localized dielectric weak spots such as micro-voids, inclusions, or thickness variations in the FR4 prepreg. The three early failures as well as the one late failure in the test campaign occurred in a single fabrication lot from one manufacturer. While the small sample size prevents broader conclusions regarding vendor-specific quality, in production deployment multiple burn-in failures within a lot would warrant rejecting the entire lot, and specifying high-voltage operation to the vendor upfront allows selection of higher-grade, low-void FR4. A Weibull-based model showed that early-mortality units can be eliminated before deployment by an accelerated burn-in screening procedure (e.g., 72 hours at 3000 V). While such a burn-in test consumes some fraction of equivalent operational life, this reduction is negligible (~4%) compared to the more than 100-year characteristic life expectancy.

**Table 6.** Summary of results.

| Metric | Value |
| --- | --- |
| Units tested | 32 |
| Early failures | 3 |
| Late failures | 1 |
| Burn-in recommendation | 72 h at 3000 V |
| Characteristic life (conservative) | 171 years |
| B0.1 life | 30.5 years |
| B1 life | 54 years |

The key results are summarized in Table 6. We conclude that the capacitor BTM design is highly robust in regard to high-voltage endurance and easily exceeds the required operational lifetime, provided that early mortality units are eliminated. More generally, these results demonstrate that even thin (~100 µm) internal FR4 layers in standard commercial multilayer PCBs can be reliably operated at continuous kilovolt potentials in scientific instrumentation once units with localized dielectric weak spots are screened out.

## Acknowledgments

Analytical and mathematical assistance regarding Weibull and Weibayes failure analysis as well as partial discharge failure mechanisms and Paschen curves was provided by Gemini 3.1 Pro. All AI-provided material was independently researched and verified by the authors. Use of the Linac Coherent Light Source (LCLS), SLAC National Accelerator Laboratory, is supported by the U.S. Department of Energy, Office of Science, Office of Basic Energy Sciences under Contract No. DE-AC02-76SF00515.

# Appendix A. Weibull and Weibayes Analysis

## A1. Standard Weibull

The foundation of Weibull analysis is the reliability function, $R(t)$, which is the probability that no failure occurs up to time $t$. For the 2-parameter Weibull distribution this is defined as [4][6]:

$$R(t) = \exp\left(-\left(\frac{t}{\eta}\right)^{\beta}\right) \ , \tag{4}$$

where $t$ is the time under stress, $\eta$ is the characteristic life (the time by which 63.2% of units fail), and $\beta$ is the shape parameter determining the failure rate over time. The fraction of failed units at time $t$ is given by the 2-parameter Weibull equation [4][5] [6]:

$$F(t) = 1 - R(t) = 1 - \exp\left(-\left(\frac{t}{\eta}\right)^{\beta}\right) \ . \tag{5}$$

$F(t)$ is plotted vs. time in Figure 10 for values of $\beta$ between 0.5 and 4. The derivative of $F(t)$ is the failure probability distribution [6]:

$$\frac{dF}{dt} = \frac{\beta\left(\frac{t}{\eta}\right)^{\beta}}{t} \exp\left(-\left(\frac{t}{\eta}\right)^{\beta}\right) \ . \tag{6}$$

This is plotted vs. time in Figure 11 for the same values of $\beta$. As $\beta$ increases, the probability of failure is more concentrated around the characteristic life $\eta$.

From equation (5) we derive a linearized version of the Weibull equation [6]:

$$\boxed{\ln\left(-\ln\left(1 - F(t)\right)\right) = \beta(\ln(t) - \ln(\eta)) = \beta \ln(t) + b} \ , \tag{7}$$

where $b = -\beta \ln(\eta)$, or:

$$\boxed{\eta = \exp\left(-\frac{b}{\beta}\right)} \ . \tag{8}$$

Equation (7) is a linear equation in $\ln(t)$ and can be approximated using a chi-squared fit. For a set of $r$ failures that occurred at times $t_i, i = 1..r$, we can plot $\ln\left(-\ln\left(1 - F(t_i)\right)\right)$ vs. $\ln(t_i)$ and solve for $\beta$ and $\eta$. For $F(t_i)$ we use Benard’s approximation for median rank [6]:

$$\boxed{F(t_i) = \frac{i - 0.3}{N + 0.4}} \ , \tag{9}$$

where $N$ is the total number of units used in the experiment. Note that the failures are to be ordered in sequence of ascending failure time, and $N$ includes the units that did not fail (“suspensions”).

## A2. Standard Weibayes

A standard 2-parameter Weibull analysis extracts the shape parameter $\beta$ empirically from test data, which requires a minimum of two observed failures. Because the accelerated life testing of the BTM prototypes yielded, aside from a few early mortality cases, only one late case, an empirical derivation of $\beta$ is impossible for the late-time wear-out mechanism and a value for $\beta$ has to be known or assumed. This 1-parameter Weibull (Weibayes) method is detailed below.

If a batch of $N$ identical units is tested for time $t$, and the measurements are independent, the probability that all $N$ units survive is the product of their individual survival probabilities:

$$P_{\text{survival}}(N) = [R(t)]^N = \left[\exp\left(-\left(\frac{t}{\eta}\right)^{\beta}\right)\right]^N = \exp\left(-N\left(\frac{t}{\eta}\right)^{\beta}\right) \ . \tag{10}$$

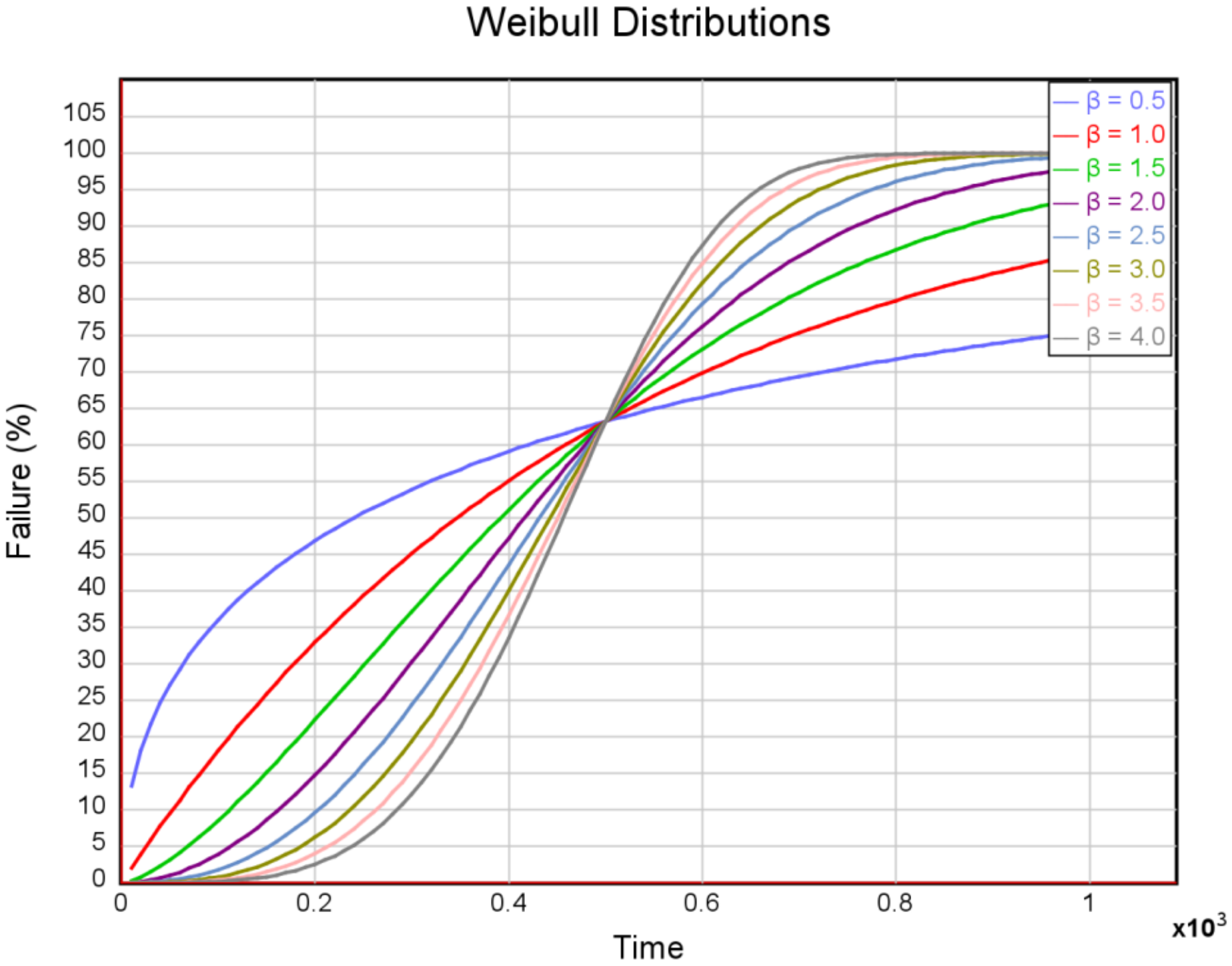

**Figure 10**. Weibull plot of failure expectation vs. time for values of $\beta$ between 0.5 and 4.

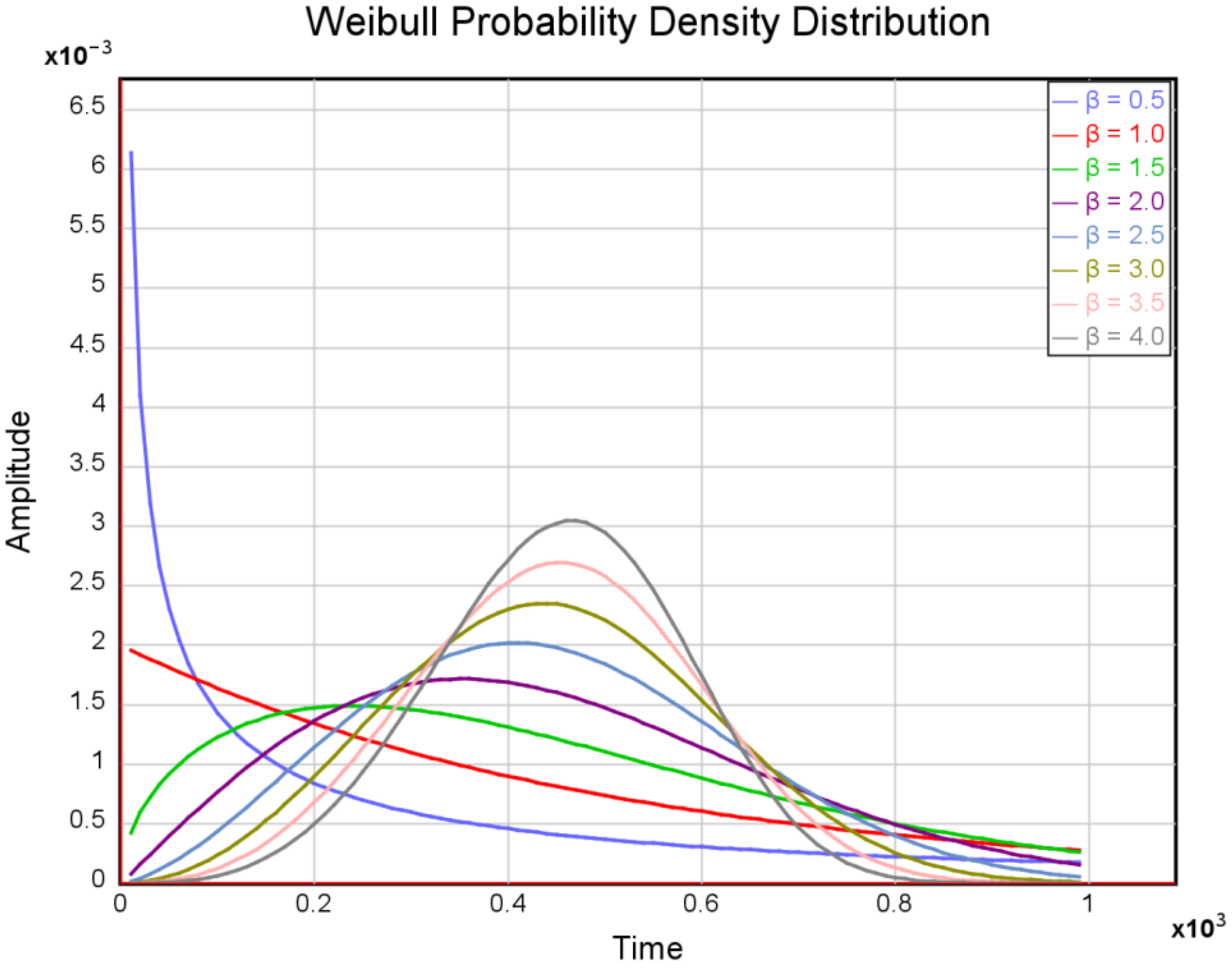

**Figure 11.** Weibull probability distributions for values of $\beta$ between 0.5 and 4.

If multiple tests $i$ are performed with different numbers of units $N_i$ and where possibly different characteristic life values $\eta_i$ are present, the total probability of yielding zero failures across the entire test campaign is the product of the survival probabilities of each test:

$$P_{\text{total survival}} = \prod_i \exp\left(-N_i \left(\frac{t_i}{\eta_i}\right)^\beta\right) = \exp\left(-\sum_i N_i \left(\frac{t_i}{\eta_i}\right)^\beta\right) \;. \tag{11}$$

If tests were performed with different voltages $V_i$ the corresponding $\eta_i$ change according to the threshold inverse power law (IPL) [4][5][23]:

$$\eta_i = \frac{k}{(V_i - V_t)^n} \;, \tag{12}$$

with $k$ some constant and $V_t$ a (possibly 0) threshold voltage and the exponent $n$ is known as the voltage endurance coefficient (VEC). In terms of the characteristic life $\eta_0$ at some nominal operating voltage $V_0$ we therefore have:

$$\eta_i = \eta_0 \left(\frac{V_0 - V_t}{V_i - V_t}\right)^n \;. \tag{13}$$

Substituting this into equation (11) we get:

$$P_{\text{total survival}} = \exp\left(-\sum_i N_i \left(\frac{t_i}{\eta_0}\left(\frac{V_i - V_t}{V_0 - V_t}\right)^n\right)^\beta\right) \;. \tag{14}$$

Therefore, we can also define an equivalent time $t_{\text{eq},i}$ that the test would have to have run for, assuming it had run at the operating voltage $V_0$ instead of at $V_i$:

$$t_{\text{eq},i} = t_i \left(\frac{V_i - V_t}{V_0 - V_t}\right)^n = t_i \, A_{f,i} \;, \tag{15}$$

where the factor $A_{f,i}$ is called the acceleration factor. Thus, we can write:

$$P_{\text{total survival}} = \exp\left(-\sum_i N_i \left(\frac{t_{\text{eq},i}}{\eta_0}\right)^\beta\right) \;. \tag{16}$$

To find the worst-case characteristic life $\eta_{0,\text{lower}}$ that could theoretically exist, while still allowing for the possibility of seeing zero failures in the entire test campaign, we set the probability of observing zero failures equal to some acceptable risk $1 - C$, where $C$ is the confidence level (for example 90%):

$$1 - C = \exp\left(-\sum_i N_i \left(\frac{t_{\text{eq},i}}{\eta_{0,\text{lower}}}\right)^\beta\right) \;. \tag{17}$$

In other words, if the true lifespan of the units were exactly $\eta_{0,\text{lower}}$ there would only be a $1 - C$ (10% in the example) chance that the test campaign would have had zero failures overall. We solve for $\eta_{0,\text{lower}}$:

$$-\ln(1 - C) = \sum_i N_i \left(\frac{t_{\text{eq},i}}{\eta_{0,\text{lower}}}\right)^\beta = \frac{1}{\eta_{0,\text{lower}}^\beta} \sum_i N_i \, t_{\text{eq},i}^\beta \;. \tag{18}$$

Cross multiplication yields:

$$\eta_{0,\text{lower}}^\beta = \frac{\sum_i N_i \, t_{\text{eq},i}^\beta}{-\ln(1 - C)} \;. \tag{19}$$

Thus, we arrive at the 1-parameter Weibull equation [5], often referred to as the Weibayes equation:

$$\eta_{0,\text{lower}} = \left[\frac{\sum_i N_i \, t_{\text{eq},i}^\beta}{-\ln(1 - C)}\right]^{\frac{1}{\beta}} \;. \tag{20}$$

This estimates the lower bound for the zero-failure scenario. For data sets containing zero or more failures, the following generalized form is used [5][6]:

$$\boxed{\eta_{0,\text{lower}} = \left[\frac{2\sum_i N_i \, t_{\text{eq},i}^{\beta}}{\chi^2_{C,2r+2}}\right]^{\frac{1}{\beta}}} \quad . \tag{21}$$

Here $\chi^2_{C,2r+2}$ is the chi-square distribution value at a confidence level $C$ with $2r + 2$ of degrees of freedom, and $r$ is the number of failures. Since $\chi^2_{C,2} = -2\ln(1 - C)$, the zero-failure equation (20) is the same as equation (21) evaluated at $r = 0$. Some useful values for $\chi^2_{C,2r+2}$ at $C = 90$ are [5]:

$$\begin{array}{rl}
\chi^2_{0.9,2} = 4.605 & r = 0 \\
\chi^2_{0.9,4} = 7.779 & r = 1 \\
\chi^2_{0.9,6} = 10.64 & r = 2 \\
\chi^2_{0.9,8} = 13.36 & r = 3 \\
\chi^2_{0.9,10} = 15.99 & r = 4 \\
\chi^2_{0.9,12} = 18.55 & r = 5
\end{array} \quad . \tag{22}$$

When computing a lower bound for the expected life and there are some failures, there are two possibilities:

If there is good reason to believe that the failures are *not* due to the primary failure mode being investigated, one can compute the lower bound using equation (21) with $r = 0$, i.e., assuming zero failures, while still taking credit for the stress endured by the failed units until the time of their failure.

If the failures *are* believed to be due to the primary failure mode, then equation (21) should be used with $r$ set to the number of failures.

Note that the difference between these two possibilities is simply the number in the denominator of equation (21).

## A3. Step-Stress Weibayes

In case the same boards are used in several subsequent stress test steps, then the equivalent time values need to be calculated and summed first [5]. In that case,

$$t_{\text{eq},i} = \sum_j t_{\text{eq},i,j} \quad , \tag{23}$$

where the index $j$ sums over stress test steps. With that proviso, equation (21) can again be used.

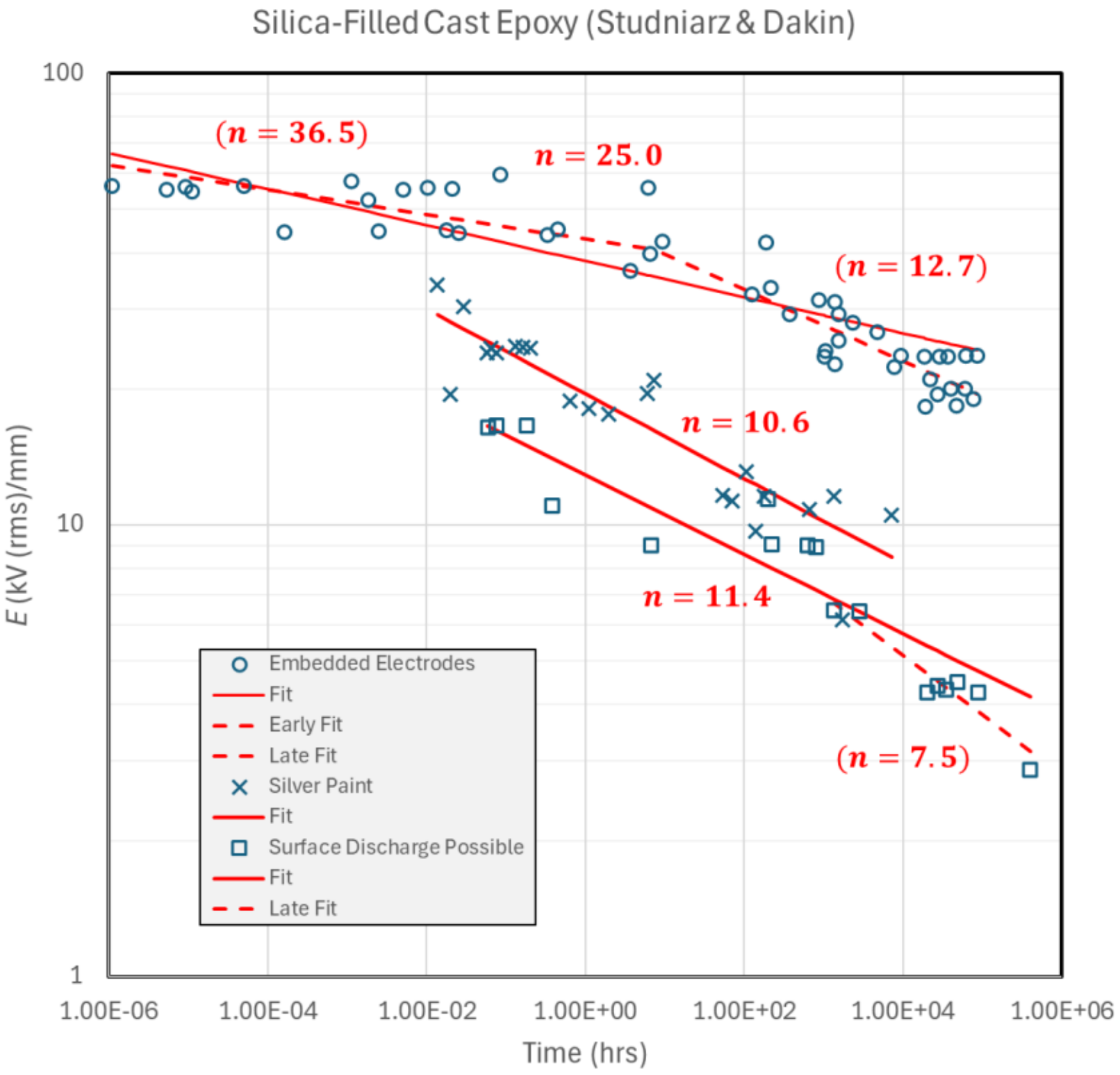

**Figure 12.** Voltage endurance tests of silica-filled cast epoxy by Studniarz and Dakin [24].

## Appendix B. Voltage Endurance Coefficient

The voltage endurance coefficient (VEC) of several insulators and dielectrics has been measured in the past.

In Figure 12 we present a reanalysis of data on voltage endurance tests that were performed by Studniarz and Dakin [24]. They studied the voltage endurance of 72-74% (by weight) silica-filled cast epoxy with special attention paid to the arrangement of electrodes. The data were collected using AC high voltage at various frequencies.

Since no explicit VEC is computed in the reference, a fit was made to digitized versions of the graphs in their paper. Analogous to equation (12), the voltage endurance equation in this case is:

$$t = \frac{k}{E^n} \quad , \tag{24}$$

where $k$ is a constant, $t$ the time until failure (in hours), $E$ the applied electric field in kV/mm, and $n$ the VEC. Studniarz and Dakin do not assume a threshold electric field below which no wear takes place. Since time is plotted horizontally in Figure 12 the fit is of the form:

$$E = \left(\frac{k}{t}\right)^{1/n} \quad , \tag{25}$$

with $k$ and $n$ parameters of the fit.

Studniarz and Dakin plot three separate data sets. The simplest experimental arrangement allowed some potential surface discharge to occur, and is plotted as the square data points in the graph. The fit yielded a VEC of about 11.4, although it is apparent that at longer durations the slope of the curve is steeper. Taking just the last 8 points we fit a VEC of about 7.5.

**Table 7.** Some voltage endurance coefficients of insulators [25].

| Material | Thickness (mm) | Initial Electric Strength (kV/mm) | VEC |
| --- | --- | --- | --- |
| PVC (Poly-Vinyl Chloride) | 1.4 | 25 | 14 |
| EPR (Ethylene-Propylene Rubber) | 1 | 34 | 20 |
| PP (Poly-Propylene Film) | 0.0254 | 350 | 20 → 8 (5) |
| PET (Poly-Ethylene Terephthalate) | 0.07 | 135 | 8 |
| PE (Poly-Ethylene) | 0.8 | 52 | 12.4 → 11 (8) |

The second dataset, shown in the plot as crosses, used silver paint for the electrodes, and a VEC of about 10.6 was fit.

The last dataset (circles) used electrodes that were cast into the epoxy, yielding the highest VEC values. Overall, the VEC was fit to be about 25, but here as well it is clear that the late data have a lower VEC. In fact, fitting just the early data, we fit a VEC of about 36.5 and for the late data we obtain a VEC of about 12.7. This shows that the VEC depends to some extent on the applied electric field: lower electric field stress leads to longer survival time but with lower VEC.

Note that all VECs determined are larger than 7. The authors further observe that the life expectancy is roughly inversely proportional to the frequency [24]. This suggests that for DC operation, the VEC should generally be higher than for AC operation.

Table 7 lists several VECs of insulating materials, as reported by Pattini and Simoni [25]. While not directly applicable to the data reported here, it is clear that in general the VEC of organic insulators is rather high. The arrows in the VEC column indicate that as voltage-induced wear progresses, the VEC tends to decrease, as also observed in the Studniarz and Dakin data. The numbers in parentheses indicate the slope of the measured curve near the end. Generally, the VEC values are larger than 8, with the exception of the slope of the polypropylene curve of 5.

In sum, it is clear that the assumed value of 5 for the VEC of FR4 is extremely conservative, especially at times well before end of life.

# Appendix C. The Capacitive Void Model

The aim of this appendix is to derive a lower limit for the Partial Discharge Inception Voltage (PDIV) [4][26] for the capacitor BTM that will be used in the analysis as a threshold voltage $V_t$, below which damage due to partial discharge does not occur.

## C1. The Two-Capacitor Model

Consider a system consisting of two copper planes on either side of a layer of solid FR4 with inside it a flat air-filled void. The total distance between the copper planes is $d_{\text{total}}$, and the thickness of the air void is $t_{\text{void}}$.

Because the void and the FR4 are essentially two capacitors in series, a simple electrostatic model can be used to derive the following equation ([27], p. 383, eq. 6.10):

$$V_{\text{applied}} = V_{\text{void}} \left[ 1 + \frac{1}{\epsilon_r} \left( \frac{d_{\text{total}}}{t_{\text{void}}} - 1 \right) \right] \quad . \tag{26}$$

where $V_{\text{applied}}$ is the voltage between the copper planes, $V_{\text{void}}$ the voltage across the void, and $\epsilon_r$ is the relative permittivity of the medium. Note that since the total capacitance of a set of capacitors connected in series is independent of their order, this two-capacitor model does not depend on the void's exact location between the two copper layers. The calculation works whether the void is adjacent to a copper layer (“two capacitors”) or suspended within the bulk FR4 (“three capacitors”).

The actual voltage that is experienced by the void is thus given by:

$$V_{\text{void}} = \frac{V_{\text{applied}}}{1 + \frac{1}{\epsilon_r} \left( \frac{d_{\text{total}}}{t_{\text{void}}} - 1 \right)} \quad . \tag{27}$$

Since $V_{\text{applied}}$, $\epsilon_r$ and $d_{\text{total}}$ are constants, $V_{\text{void}}$ is only a function of the void size $t_{\text{void}}$.

## C2. Non-Linear Dielectric Breakdown in Air Gaps

It is illustrative to consider what happens in the absence of the FR4 dielectric (e.g., an air-filled hole in the material).

The breakdown voltage $V_b$ in a gas is, according to Paschen’s Law, a function of the product of the pressure in the gas $p$ and the distance over which the discharge occurs $d$ ([4], p.296, eq. 13.7):

$$V_b = f(p \, d) \quad . \tag{28}$$

Explicit forms for the function $f(pd)$ are given in Kuffel ([27], p.336, eq. 5.98) and in Dissado ([4], p.298, eq. 13.13). A typical Paschen curve is U shaped, and there is therefore a minimum breakdown voltage. Above the minimum, Paschen’s Law is often approximated using the small-gap formula ([27], p.338, eq. 5.103):

$$V_b = 24.36 \, p \, d + 6.72 \, \sqrt{p \, d} \quad , \tag{29}$$

where the pressure $p$ is in bar and $d$ is in cm. The coefficient $24.36$ represents the ionization threshold of air, while the $\sqrt{p \, d}$ term accounts for the non-linear field penalty required to bridge small distances. For $p \approx 1$ and $d \approx 1$ cm, the formula reduces to $V_b = 24.36 + 6.72 = 31.08 \, kV$, which is close to the familiar 30 kV/cm linear approximation often used as the bulk dielectric strength of air at standard temperature and pressure. But applying 30 kV/cm to a $100 \, \mu\text{m}$ gap erroneously yields a breakdown threshold of roughly $300 \, \text{V}$: linear scaling breaks down for small-scale geometries. As the gap distance approaches the mean free path of an electron, the probability of an electron striking a gas molecule to initiate a Townsend avalanche drops dramatically ([27], p.324 and ff.). Because the electrons lack sufficient volume to create secondary ionizations, a disproportionately higher electric field is required to force a breakdown.

Applying the small-gap formula to a $d = 100\ \mu\text{m}$ (0.01 cm) distance between copper layers yields:

$$V_b = 24.36\ x\ (1.013\ x\ 0.01) + 6.72\ \sqrt{1.013\ x\ 0.01} \approx 0.92\ \text{kV} \quad , \tag{30}$$

where we used that one standard atmosphere of pressure is about 1.013 bar. This shows that in a worst-case scenario where the solid FR4 dielectric is entirely absent, the small air gap resists breakdown up to approximately $920\ \text{V}$ if the pressure in the void is 1 atm and consists of dry air.

### C3. Combination

To avoid relying on arbitrary assumptions regarding internal defect geometries and gas pressures, we use the following approach. The experimentally determined Paschen curve for dry air was digitized from a graph ([4], p.297, fig. 13.5). Although the digitized minimum of the graph is about 341 V, we will use the more conservative value of 327 V mentioned in the same reference ([4], p. 296, section 13.1.4). Curves for a range of pressures between 0.1 and 2 atm are shown in Figure 13. Since the data are plotted vs. $t_{\text{void}}$ rather than $p\ t_{\text{void}}$, the digitized Paschen curve splits into different curves for different pressures. Using equation (27) with $d_{\text{total}} = 100$ μm and $\epsilon_r = 4.6$, we plot $V_{\text{void}}$ vs. $t_{\text{void}}$ as the red curve in Figure 13.

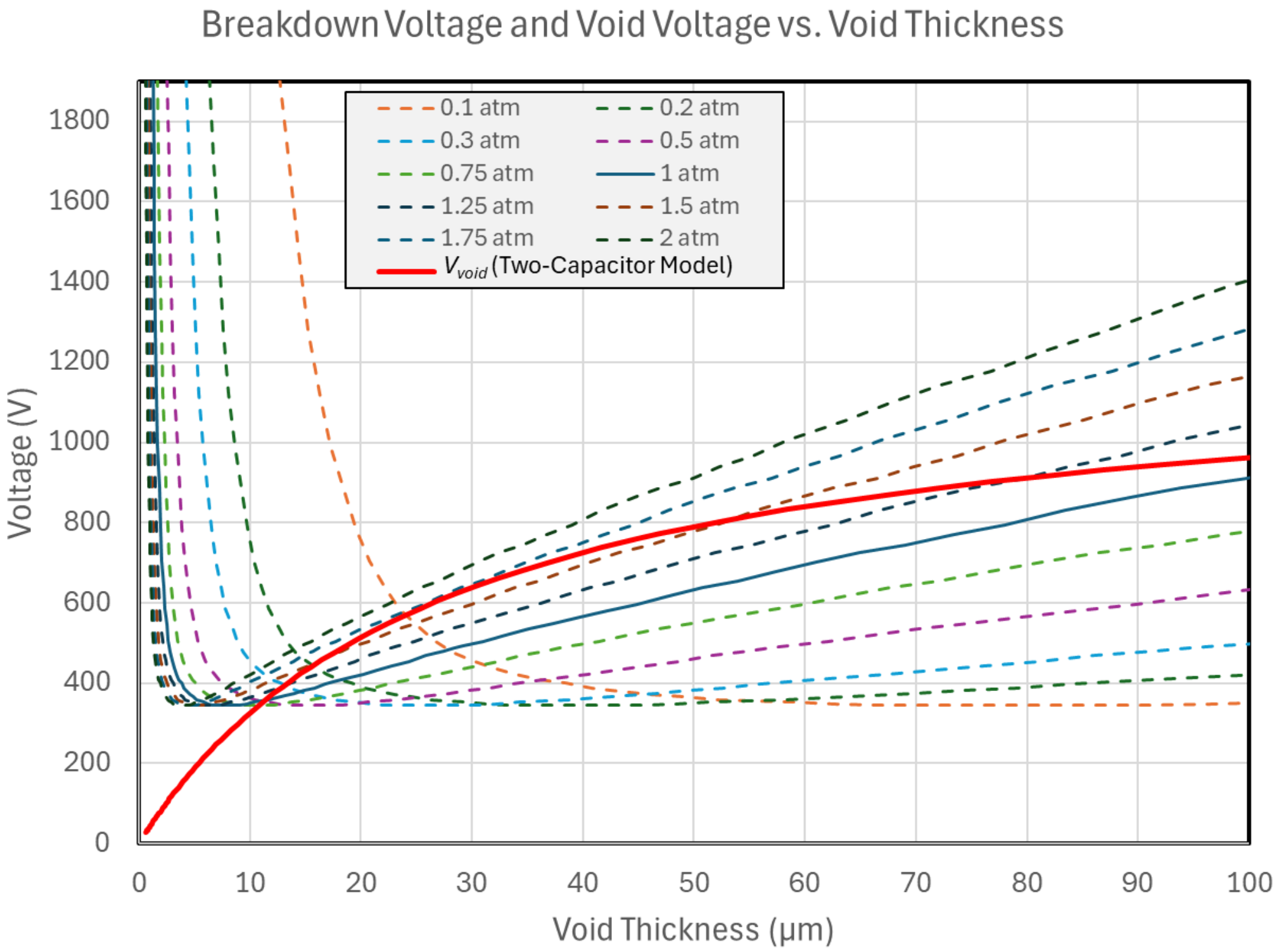

**Figure 13.** Breakdown voltage and voltage across the void according to the two-capacitor model vs. void thickness.

From the Figure, we see that if the air in the void has a pressure of 1.75 atm or greater, there is no intersection between the curve for $V_{\text{void}}$ and the corresponding Paschen curve. Below that pressure there are void sizes where the void voltage exceeds the Paschen threshold, and partial discharge may start to occur. As an example, the void voltage starts to exceed the Paschen threshold at 1 atm at $t_{\text{void}} \approx 11$ µm and continues to exceed it all the way up to 100 µm. At lower pressures, the void thickness where the void voltage exceeds the Paschen threshold is larger, and so is the Paschen threshold at that point.

In the Figure we further observe that the breakdown voltage for an air gap of exactly 100 µm at 1 atm is about 910 V, in good agreement with the result of 920 V from the approximate formula in equation (30). We also see that at lower void pressure the breakdown voltage at 100 µm is lower and at higher void pressure it is higher.

But since, a priori, neither the void thicknesses nor the air pressure in the voids are known, the most conservative assumption is that there will be some void with thickness and air pressure such that it just barely exceeds the minimum Paschen threshold of 327 V, leading to partial discharge wear-out over time.

Hence, we conclude that we should use $V_t = 327\ \text{V}$ in the threshold inverse power law as a conservative lower bound on the partial discharge inception voltage.